\documentclass[aps,reprint,prb,twocolumn,superscriptaddress,nofootinbib,longbibliography]{revtex4-2}

\usepackage{orcidlink}
\usepackage{physics}
\usepackage[export]{adjustbox}
\usepackage{placeins}
\usepackage{amssymb}
\usepackage{fancybox,xcolor}
\usepackage{wasysym}
\begin{document}
%%%%%%%%%%%%%%%%%%%%%%%%%%%%%%%%%%%%%%%%%%%%%%%%%%%%%%%%%%

\title{Controlling the interplay between high-- and low--energy oscillations\\ in a Hubbard dimer}

\author{Lukas Litzba\orcidlink{0009-0006-9953-6287}}
\email{lukas.litzba@uni-due.de}
\affiliation{Fakult\"at f\"ur Physik and CENIDE, Universit\"at Duisburg--Essen, Lotharstra{\ss}e 1, Duisburg 47057, Germany}

\author{J\"urgen K\"onig\orcidlink{0000-0003-3836-4611}}
\affiliation{Fakult\"at f\"ur Physik and CENIDE, Universit\"at Duisburg--Essen, Lotharstra{\ss}e 1, Duisburg 47057, Germany}

\author{Nikodem Szpak\orcidlink{0000-0002-5068-045X}}
\email{nikodem.szpak@uni-due.de}
\affiliation{Fakult\"at f\"ur Physik and CENIDE, Universit\"at Duisburg--Essen, Lotharstra{\ss}e 1, Duisburg 47057, Germany}

\date{\today}

%%%%%%%%%%%%%%%%%%%%%%%%%%%%%%%%%%%%%%%%%%%%%%%%%%%%%%%%%%

\begin{abstract}
 A Fermi--Hubbard dimer coupled to fermionic baths features a degenerate set of decoherence--free states. 
We discuss the relaxation processes leading towards that subspace and,
in particular, focus on the interplay between oscillations in the high-- and low--energy sector, facilitating relaxation to the limit cycle of persistent spin oscillations.
We show that the final amplitude of these oscillations strongly depends on the coupling asymmetry with the baths and can be controlled by separate tuning of these coupling strengths.
\end{abstract}

\maketitle

%%%%%%%%%%%%%%%%%%%%%%%%%%%%%%%%%%%%%%%%%%%%%%%%%%%%%%%%%%%%%%%%%%%%%%%%%%%%%%%%%%%%
\section{Introduction}

Most quantum devices rely heavily on coherent dynamics \cite{streltsov_Colloquium_2017} while decoherence, induced by the coupling between the quantum system and its environment \cite{breuerTheoryOpenQuantum2007}, acts as a limiting or efficiency--degrading factor.
Therefore, decoherence--free states, being immune to decoherence, play an essential role in all applications, e.g., in the context of quantum engines \cite{manzano_Boosting_2019,liu_effects_2024}, quantum computing \cite{zanardi_Noiseless_1997,lidar_DecoherenceFree_1998,kempe_Theory_2001}, 
quantum synchronization \cite{schmolke_MeasurementInduced_2024,halati_Controlling_2025c,cakmak_Synchronization_2026_PRA}, 
quantum scars \cite{wang_Embedding_2024}, 
or non--stationary long--time dynamics \cite{albert_Symmetries_2014,buca_Nonstationary_2019,kleinherbersRelaxationDynamicsHubbard2020,booker_Nonstationarity_2020,dubois_Symmetryinduced_2023,szpakRelaxationPersistentCurrents2024,schmolke_MeasurementInduced_2024,halati_Controlling_2025c,nairn_Controlling_2026_PRR,leung_Engineer_2026,cakmak_Synchronization_2026_PRA}. 
It is therefore important to develop techniques to address the decoherence--free subspaces in a controlled way in the dynamics and in relaxation processes.

In this work, we focus on one of the smallest quantum systems featuring these properties consisting of two quantum dots coupled to fermionic baths \cite{Samuelson+Wacker-CoupledQD_2006,PhysRevB.76.035315_2007, Fabian-CoupledQD_2012,Jang_Kim_Park_Cho_Jang_Sim_Jung_Umansky_Kim_2025},  
modeled by a Fermi--Hubbard dimer \cite{kajala_Expansion_2011,carrascal_Hubbard_2015,kleinherbersRelaxationDynamicsHubbard2020,villegas_Optimal_2024,pavlyukh_Nonequilibrium_2025,szalowski_Hubbard_2025}, i.e., a two--site Fermi--Hubbard model \cite{hubbard_Electron_1963,bruus_ManyBody_2016}. 
In particular, we show that for strong Coulomb interaction, varying separately the couplings between the sites and fermionic baths can be utilized to control the interplay between the relaxation and oscillations in the high-- and low--energy sectors  and, in this way, the relaxation towards persistent spin--oscillations.
These persistent oscillations
are known 
\cite{kleinherbersRelaxationDynamicsHubbard2020,szpakRelaxationPersistentCurrents2024} for a Fermi--Hubbard dimer or trimer coupled to fermionic baths at zero temperature (or small temperature compared to the Coulomb interaction), and can be interpreted as persistent spin currents \cite{schutz_Persistent_2003,viefers_Quantum_2004, sun_Persistent_2008,sticlet_Persistent_2013,keck_Persistent_2018,szpakRelaxationPersistentCurrents2024}. 

During the spin swap between two singly occupied sites (as described by the Heisenberg model \cite{chao_Kinetic_1977}), 
double occupations are necessary as an intermediate step. 
This causes a general slowdown due to the large energy required for the doublon--holon creation,
typical for relaxation or thermalization processes in strongly interacting Fermi--Hubbard systems
\cite{avigo_Doublon_2020,schallerEnvironmentinducedDecayDynamics2022}. 
Moreover, in isolated quantum systems,
not only the creation but also the recombination of these pairs may be suppressed, for example, in a Mott insulator with a large Mott gap, because their large energy 
must be compensated for by many small--energy excitations 
\cite{eckstein_Thermalization_2009, sensarma_Lifetime_2010,strohmaier_Observation_2010,murakami_Photoinduced_2025}.
However, this slowdown, induced by doublon--holon recombination, does not take place in our case due to a free energy exchange with the baths.

This paper is organized as follows.
In Section \ref{sec:model}, we introduce the model and the Redfield equation \cite{redfieldTheoryRelaxationProcesses1957,breuerTheoryOpenQuantum2007} 
and discuss their main properties such as final states of the evolution. 
In Section \ref{sec:Osci}, we present our main findings regarding the persistent oscillations and discuss various parameter regimes.
Finally, we conclude and give suggestions for an experiment in Section \ref{sec:Exp}.

%%%%%%%%%%%%%%%%%%%%%%%%%%%%%%%%%%%%%%%%%%%%%%%%%%%%%%%%%%%%%%%%%%%%%%%%%%%%%%%%%%%%%%%%%%%%%
\section{Fermi--Hubbard dimer}\label{sec:model}

\begin{figure}
 \includegraphics[width=0.9\linewidth]{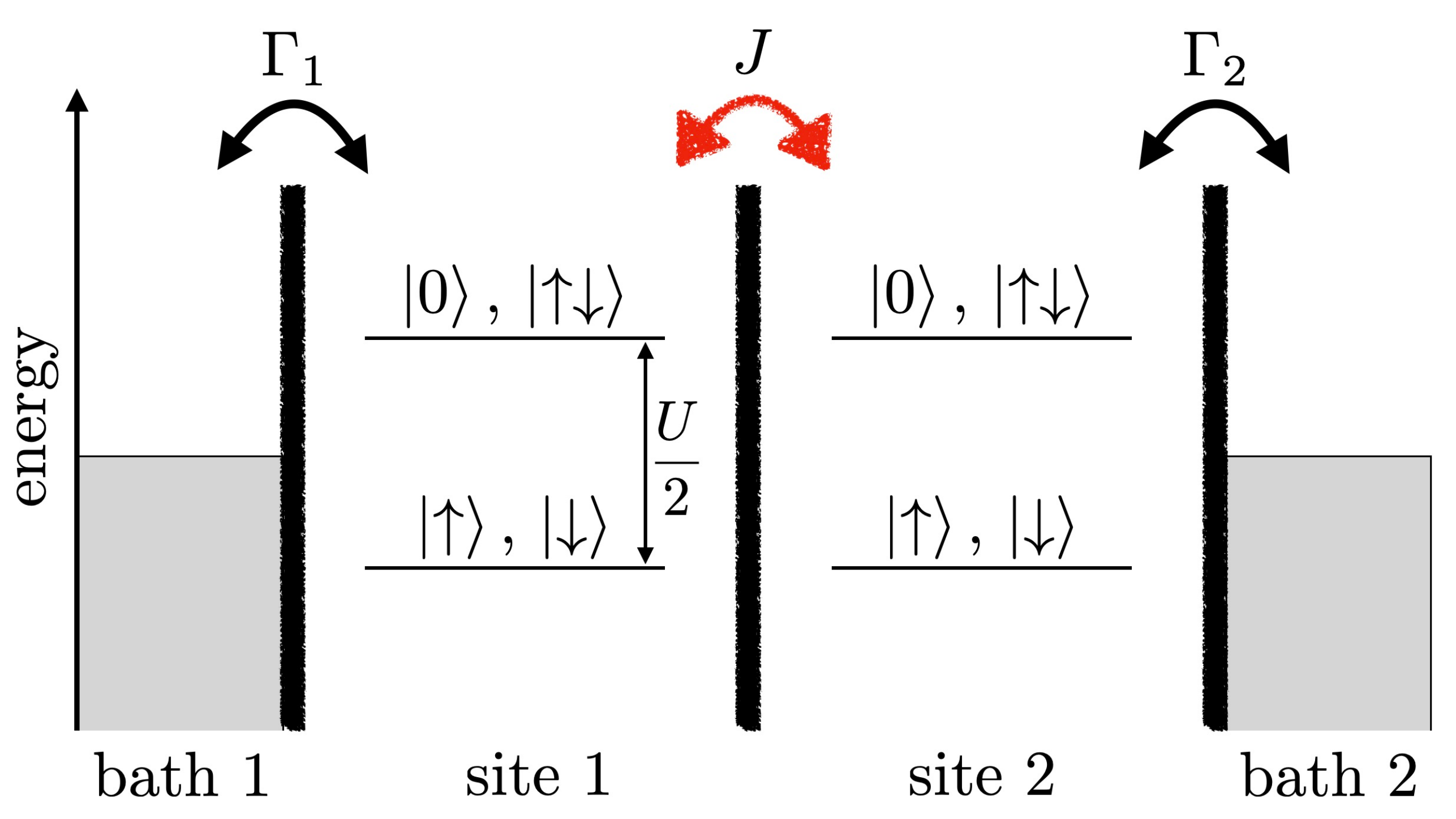}
    \caption{A Fermi--Hubbard dimer with inter--site hopping $J$. Each site of the dimer is coupled with strength $\Gamma_1$ or $\Gamma_2$ to its own bath at zero temperature. The chemical potentials and the onsite energies are chosen such that single occupations belong to the low--energy sector while empty or doubly occupied sites belong to the high--energy sector. Both sectors are separated by the Coulomb interaction $U/2$.}
    \label{fig:dimer}
\end{figure}

We consider a Fermi--Hubbard dimer coupled to fermionic baths (cf. Fig. \ref{fig:dimer})
where the dimer itself is described by the two--site Fermi--Hubbard Hamiltonian \cite{hubbard_Electron_1963,bruus_ManyBody_2016}
\begin{multline}\label{Hdimer}
    H_\mathrm{Dimer}= \varepsilon \sum_{l=1}^2 \sum_{\sigma=\uparrow, \downarrow} d_{l,\sigma}^\dagger d_{l,\sigma} + U \sum_{l=1}^2 d_{l,\uparrow}^\dagger d_{l,\uparrow}d_{l,\downarrow}^\dagger d_{l,\downarrow}\\
    - J\sum_{\sigma=\uparrow, \downarrow}\left(d_{1,\sigma}^\dagger d_{2,\sigma}+ \mathrm{H.c.}\right)
\end{multline}
with fermionic annihilation operators $d_{l,\sigma}$ at site $l=1,\,2$ with spin $\sigma=\uparrow, \downarrow$. The first term describes the onsite energy $\varepsilon$ of each electron which is added to the dimer, while the second term additionally increases the energy by the Coulomb onsite--interaction $U$ if a site is doubly occupied.
Both sites are coupled together by the last term with the tunneling amplitude $J$. 
Each site of the dimer is coupled via the tunneling Hamiltonian 
\begin{equation}
    H_\mathrm{C}=\sum_{k, l, \sigma}(\gamma_{l,k}d^\dagger_{l, \sigma}b_{l,\sigma,k}+\mathrm{H.c.})
\end{equation}
to a separate fermionic bath with the total bath Hamiltonian $ \displaystyle H_\mathrm{B}~\!\!=~\!\!
\sum_{k, l, \sigma}\varepsilon_{l, k} b_{l,\sigma,k}^\dagger b_{l,\sigma,k}$. 
Here, $ b_{l,\sigma,k}$ is the fermionic annihilation operator of mode $k$ in bath $l=1,2$ with spin $\sigma=\uparrow,\downarrow$. 
The tunnel couplings $\gamma_{l,\sigma,k}$ can be grouped together into the spectral coupling density $\Gamma_{l}(\omega)= 2\pi \sum_k |\gamma_{l,k}|^2 \delta (\omega - \varepsilon_{l,k})$, where, in the following, 
we consider the wideband limit in which $\Gamma_{l}(\omega)=\Gamma_l$ is independent of the energy.
The couplings $\Gamma_1$ and $\Gamma_2$ may differ from each other and 
we define an asymmetry parameter $x=\Gamma_2/(\Gamma_1+\Gamma_2)$ such that $\Gamma_1=(1-x)\,\Gamma$ and $\Gamma_2=x\,\Gamma$ for $\Gamma = \Gamma_1 + \Gamma_2$.
This asymmetry will play a crucial role in the following.

In Subsection \ref{sec:Red}, we present the Redfield--II equation that we use later to describe the dimer dynamics, in particular the relaxation towards the low--energy sector, induced by the interaction with the baths. In Subsection \ref{sec:low_en}, we have a look at the low--energy states in more detail. 

%%%%%%%%%%%%%%%%%%%%%%%%%%%%%%%%%%%%%%%%%%%%%%%%%%%%%%%%%%%%%%%%%%%%%%%%%%%%%%%%%%%%%%%%%%%%%
\subsection{Redfield equation}\label{sec:Red}

Due to the Coulomb interaction term in Eq. \eqref{Hdimer}, no exact solution for the total Hamiltonian $H=H_\mathrm{Dimer}+H_\mathrm{C}+H_\mathrm{B}$ is known.
However, in the regime of weak coupling with the baths, it is possible to approximately describe the dynamics of the reduced density matrix $\rho(t)$ of the dimer by the Redfield--II equation%
\footnote{Here, we  have neglected the imaginary contributions in order to preserve the positivity of the time evolution \cite{litzbaRelaxationsdynamikQuantenpunktsystemenBeschreibung2022,litzbaEffectiveTimedependentTemperature2025}. In addition, we consider only the static Redfield equation, i.e., Redfield--II, instead of the Redfield--I equation with time--dependent prefactors, because we are mainly interested in strong Coulomb interaction. According to Ref. \cite{litzbaEffectiveTimedependentTemperature2025}, the Redfield--I and Redfield--II lead to similar results for times large compared to $t\sim 2/U$. }\cite{redfieldTheoryRelaxationProcesses1957,breuerTheoryOpenQuantum2007,litzbaEffectiveTimedependentTemperature2025}
\begin{multline}\label{RedII}
    \frac{\mathrm{d}}{\mathrm{d}t}\rho (t) = -i \left[H_\mathrm{Dimer}+H_\mathrm{Dimer,Lamb},\rho (t)\right]\\+ \sum_{\alpha,l,\sigma}\sum_{\Delta E,\Delta E'}\frac{f_\alpha(\Delta E)+f_\alpha(\Delta E')}{2}\\
    \times
    \Biggl (K^\alpha_{l,\sigma}(\Delta E)\, \rho(t)\, K^\alpha_{l,\sigma},\sigma(\Delta E')^\dagger \\
	 - \frac{1}{2} \left\{ K^\alpha_{l,\sigma},\sigma(\Delta E')^\dagger K^\alpha_{l,\sigma},\sigma(\Delta E), \rho(t) \right\}\Biggr)
\end{multline}
with $l \in \{1,2\}$, $\alpha \in \{+,-\}$, $\sigma\in\{\uparrow, \downarrow\}$, and $\Delta E$ being all differences between eigenenergies of $H_\mathrm{Dimer}$. 
The renormalization (or Lamb--shift) term
\begin{multline}\label{Lampshift}
    H_\mathrm{Dimer,Lamb}=i \sum_{\substack{l,\alpha, \sigma \\ \Delta E, \Delta E'}} \frac{f_{\alpha}(\Delta E') - f_{\alpha}(\Delta E)}{4}\\
    \times
	K^\alpha_{l,\sigma}(\Delta E')^\dagger K^\alpha_{l,\sigma}(\Delta E)
\end{multline}
and the jump operators
\begin{equation}
   K^\pm_{l,\sigma}(\Delta E) = \sqrt{\Gamma_l}\sum_{i,j} \delta_{E_i-E_j,\pm \Delta E} \ketbra{E_i}{E_i} d_{l,\sigma}^\pm \ketbra{E_j}{E_j}
\end{equation}
for $l=1,2$. 
Here, we assumed that the baths are initially in the Gibbs state $\rho_{\text{B}}(0)\sim \exp\left(-\beta H_\mathrm{B} \right)$ with the inverse temperature $\beta$ and the chemical potential at zero energy. The bath mode occupations corresponding to the energy differences $\Delta E$ are described by
the Fermi function $f_+(\Delta E)=1/(e^{\beta \Delta E}+1)$, and $f_-(\Delta E)=1-f_+(\Delta E)$.
The states $\ket{E_i}$ are eigenstates of $H_\mathrm{Dimer}$ with eigenenergies $E_i$.
Here and in the following, we set $\hbar\equiv 1$ for simplicity.

As seen from the jump operators, the Redfield equation describes transitions between energy eigenstates of the dimer. In consequence, the dimer is mainly driven towards its Gibbs state $\sim \exp\left(-\beta H_\mathrm{Dimer}\right)$.
An additional feature of the Redfield equation is that it fulfills local conservation laws \cite{tupkaryFundamentalLimitationsLindblad2022}, e.g. the continuity equation, which is necessary to describe relaxation towards persistent spin oscillations as discussed in  \cite{kleinherbersRelaxationDynamicsHubbard2020, szpakRelaxationPersistentCurrents2024}.
Nevertheless, a disadvantage of the Redfield equation is that, in general, the positivity of the density matrix may not be preserved during the time evolution. However, for the regime under consideration, the Redfield--II equation presented in Eq. \eqref{RedII} shows no problematic behavior. 

%%%%%%%%%%%%%%%%%%%%%%%%%%%%%%%%%%%%%%%%%%%%%%%%%%%%%%%%%%%%%%%%%%%%%%%%%%%%%%%%%%%%%%%%%%%%%
\subsection{Low--energy sector}\label{sec:low_en}

In the following, we choose $\varepsilon=-\frac{U}{2}$ as simplification which leads to degeneracy between empty and doubly occupied sites
guaranteeing particle--hole symmetry. 
In this case, the spectrum of the dimer splits into a high--energy sector, where at least one of the sites is almost empty or doubly occupied, and a low--energy sector, where both sites are mainly singly occupied. 
For strong Coulomb interaction, $U\gg J$, the low-- and the high--energy sectors are clearly separated by an energy gap $\sim U/2$.

The ground state of each isolated site is degenerate and is given by single electron occupation, $\ket{\uparrow}$ or $\ket{\downarrow}$ (cf. Fig. \ref{fig:dimer}). However, taken together, the tunneling term $J$ leads to a unique ground state. 
\begin{equation}
\begin{split}
    \ket{\widetilde{S}}&= \frac{\ket{S}+\kappa(J/U)\ket{DH}}{\sqrt{1+\kappa^2(J/U)}}\\
    &=\ket{S}+ 2\frac{J}{U}\ket{DH}+ \mathcal{O}\left(\frac{J^2}{U^2}\right)\,,
\end{split}
\end{equation}
that is mainly given by the antisymmetric superposition, $\ket{S}=(\ket{\uparrow,\downarrow}-\ket{\downarrow,\uparrow})/\sqrt{2}$ (singlet),
of singly occupied sites and is related to the low--energy tunneling transition between $\ket{\uparrow, \downarrow}$ and $\ket{\downarrow,\uparrow}$. This transition is not a direct process, but proceeds via a double--occupation step, e.g. $\ket{\uparrow, \downarrow}\leftrightarrow \ket{\uparrow\downarrow,0} \leftrightarrow \ket{\downarrow,\uparrow}$. Thus, the ground state also includes a small contribution $\kappa(J/U)=\frac{4J/U}{1+\sqrt{1+(4J/U)^2}}$ of doublon--holon pairs,
$\ket{DH}=(\ket{\uparrow \downarrow,0}+\ket{0,\uparrow \downarrow})/\sqrt{2}$. 

For zero temperature, i.e., $\beta\rightarrow \infty$, the dimer is generally driven towards its ground state $\ket{\widetilde{S}}$ by the jump operators of the Redfield equation.  However, before reaching the ground state, the state may be trapped in the decoherence--free subspace%
\footnote{Decoherence--free subspace is the kernel of the dissipative part $\mathcal{D}$ in the Liouville equation $\frac{\mathrm{d}}{\mathrm{d}t}\rho(t)=- i[H_\mathrm{Dimer},\rho(t)]+\mathcal{D}\rho(t)$.},
spanned by the low--energy states $\ket{\uparrow,\uparrow}$, $\ket{\downarrow,\downarrow}$, $\ket{T_0}$, and $\ket{\widetilde{S}}$. 
This results in a dissipation--induced quantum limit cycle whose orbit parameters are determined by the initial state and the interaction with the environment.
For example, for the initial state $\rho_0=\ket{\uparrow,0}\bra{{\uparrow,0}}$, the limit cycle is given by
\begin{multline}\label{rho(t)limtcycle}
    \rho(t)\approx \frac{1}{2}\ket{\uparrow,\uparrow}\bra{\uparrow,\uparrow}+c_T\ket{T_0}\bra{T_0}+c_S \ket{\widetilde{S}}\bra{\widetilde{S}}\\
    + c_\psi \ket{\psi (t)}\bra{\psi (t)}
\end{multline}
where $\ket{T_0}=(\ket{\uparrow,\downarrow}+\ket{\downarrow,\uparrow})/\sqrt{2}$ is a triplet state and $ \ket{\psi (t)}= \frac{1}{\sqrt{2}}\left(e^{i \Delta E t +i \varphi }\ket{T_0}+\ket{\widetilde{S}}\right)$ describes persistent oscillations between $\ket{\uparrow, \downarrow}$ and $\bra{\downarrow,\uparrow}$ with a phase $\varphi$ determined during the relaxation process. The oscillation frequency is given by the energy difference $\Delta E = \frac{U}{2}(\sqrt{1+(4J/U)^2}-1)\approx 4\frac{J^2}{U}+ \mathcal{O}(J^4/U^3)$ between the eigenenergies of the triplet $\ket{T_0}$ and the ground state $\ket{\widetilde{S}}$. 
The amplitude of this oscillation is related to the coherences between the triplet and the singlet,
\begin{equation}
    \frac{1}{2}c_\psi= \left|\left<T_0\left|\rho_\infty\right|\widetilde{S}\right>\right| = \left|\left<T_0\left|\rho_\infty\right|S\right>\right| + \mathcal{O}\left(\frac{J}{U}\right)\,.
\end{equation}
with $\rho_\infty = \rho(\infty)$. 
This amplitude and the coefficients $c_T, \text{ and }c_S $ depend on the interplay between oscillations in the high-- and low--energy sector and the relation between $\Gamma_1,\, \Gamma_2,\,J\text{ and }U$ which will be discussed in the following. 

%%%%%%%%%%%%%%%%%%%%%%%%%%%%%%%%%%%%%%%%%%%%%%%%%%%%%%%%%%%%%%%%%%%%%%%%%%%%%%%%%%%%%%%%%%%%%
\section{Persistent oscillations}\label{sec:Osci}
\begin{figure}
    \centering
    \includegraphics[width=\linewidth]{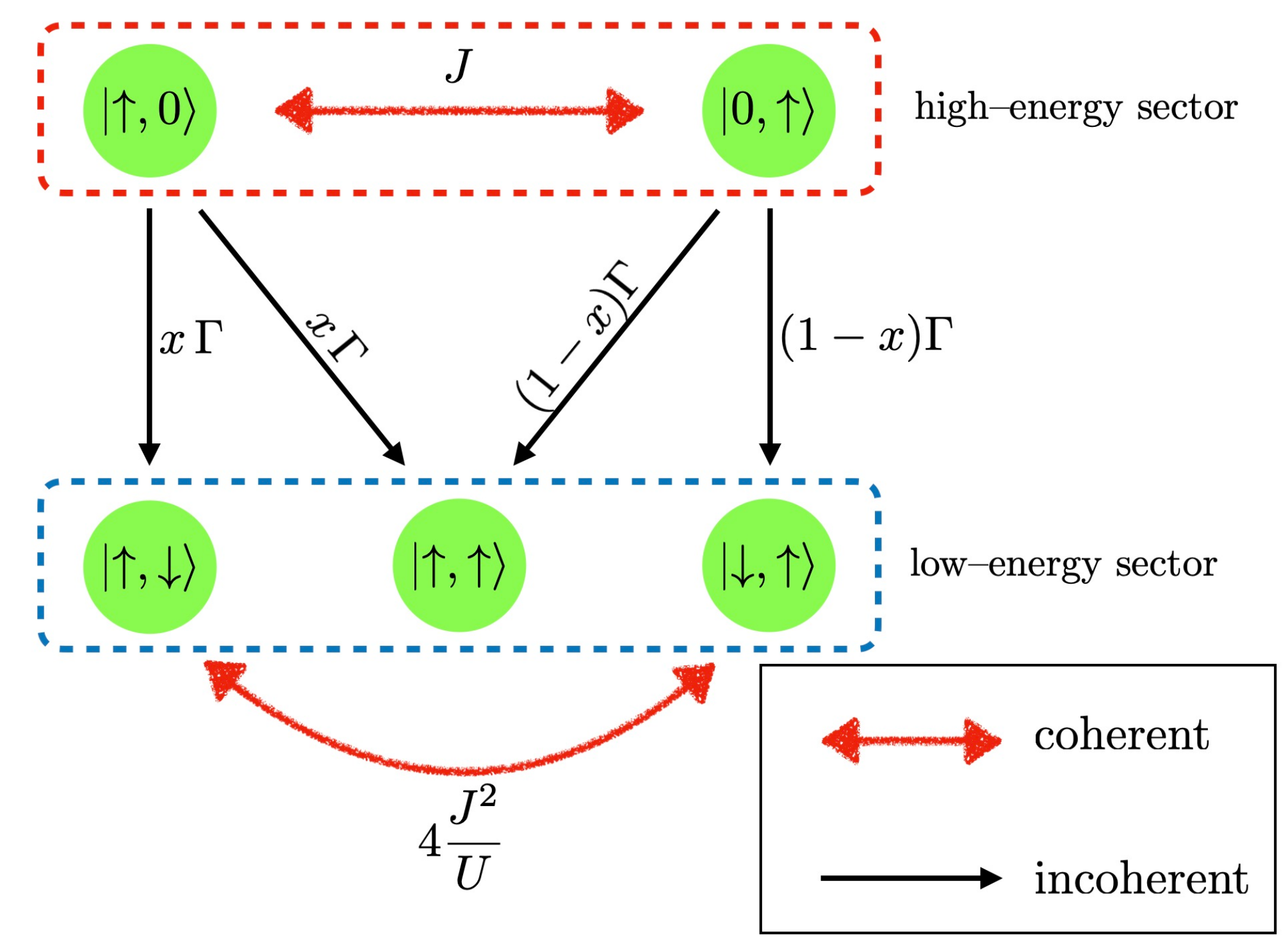}
    \caption{Diagram of possible transitions starting from the initial state $\rho_0=\ket{\uparrow,0}\bra{\uparrow,0}$ at zero temperature of the baths and for strong Coulomb interaction $U\gg J$. Incoherent processes are indicated with black arrows, while coherent processes are indicated with red arrows. The transition rates from the high-- to the low--energy sector are given by $\Gamma_1=(1-x)\Gamma$ and $\Gamma_2=x\Gamma$}. 
    \label{fig:schematic_dynamic}
\end{figure}
\begin{figure}
    \includegraphics[width=0.95\linewidth]{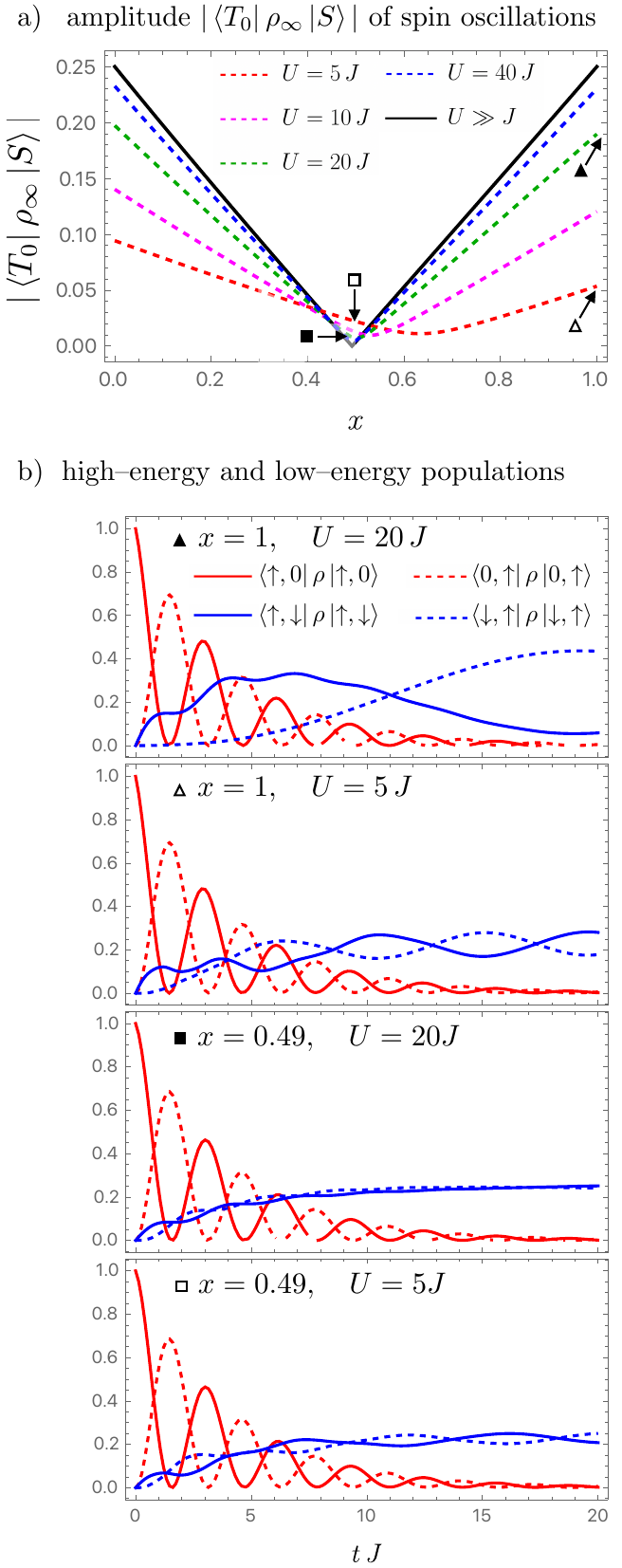}
    \caption{ In a), the absolute value of the coherence between the triplet and the singlet, $|\left<T_0\right|\rho_\infty \left|S\right>|$, for the limit cycle is shown as a function of the asymmetry parameter $x$ for $\Gamma=\frac{J}{4}$ and various strengths of the Coulomb interaction $U$. The initial state is $\rho_0=\ket{\uparrow,0}\bra{\uparrow,0}$ and the baths are at zero temperature. Specific values of parameters are indicated with symbols for which the high--energy and the low--energy populations are shown as functions of time $t$ in b).}  
    \label{fig:ST_0+occupations_tJggG}
\end{figure}

\begin{figure}
    \includegraphics[width=0.95\linewidth]{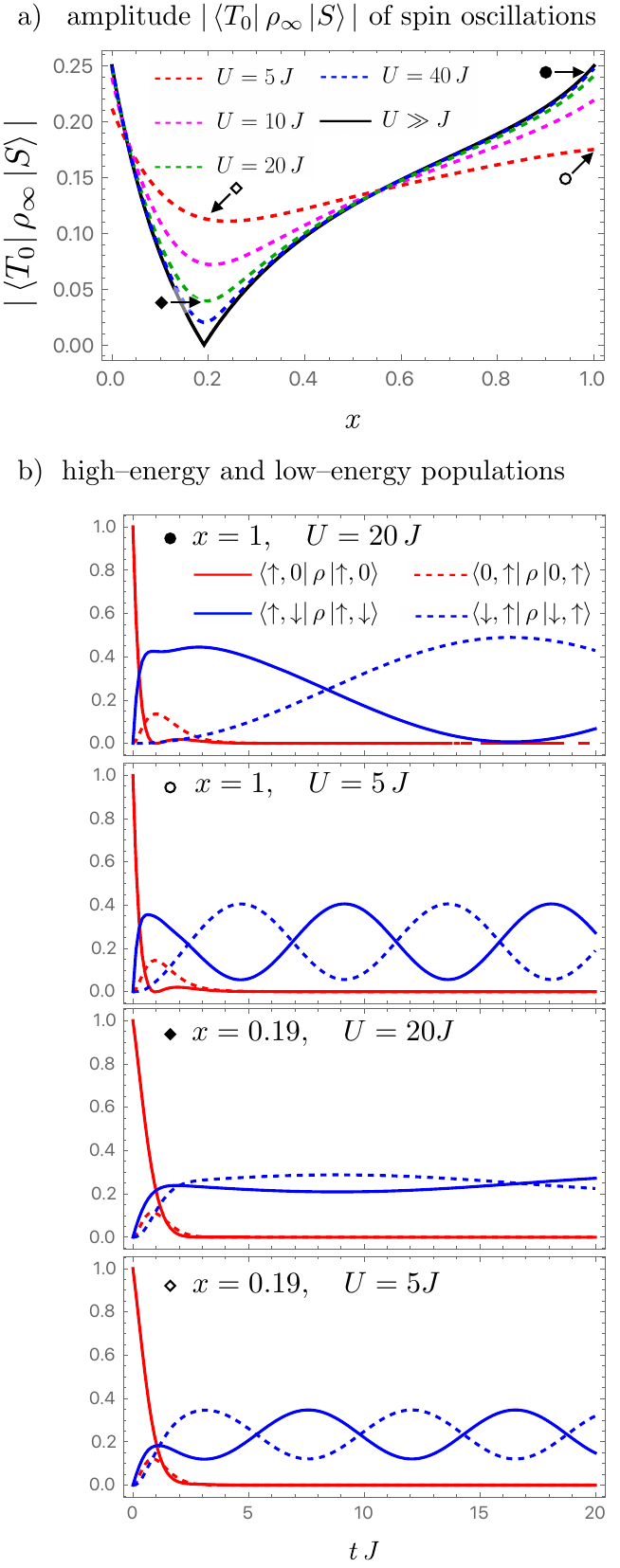}
    \caption{ Same as Fig. \ref{fig:ST_0+occupations_tJggG} but here for $\Gamma= 2J$,  $|\left<T_0\right|\rho_\infty \left|S\right>|$ is shown in a) as a function of the asymmetry parameter $x$. In b), the the high--energy and the low--energy populations are shown as functions of time $t$.}
    \label{fig:ST_0+occupations_tJllG}
\end{figure}

In order to create persistent oscillations between $\ket{\uparrow,\downarrow}$ and $\ket{\downarrow,\uparrow}$, it is necessary to create an asymmetry between site 1 and site 2, for example, by a localized initial state%
\footnote{It is also possible to create the asymmetry by introducing tunnel couplings that depend not only on the site but also on the spin.}
such as $\rho_0=\ket{\uparrow,0}\bra{{\uparrow,0}}$. For this state,
all possible relaxation processes are schematically sketched in Fig. \ref{fig:schematic_dynamic}.
On the one hand, there are incoherent transitions from the high--energy states $\ket{\uparrow,0}$ and $ \ket{0,\uparrow}$ to the low--energy states $\ket{\uparrow,\uparrow},\, \ket{\uparrow,\downarrow} \text{ and }\ket{\downarrow,\uparrow}$, while on the other hand there are coherent oscillations with frequency $J$ between $\ket{\uparrow,0}$ and $ \ket{0,\uparrow}$ in the high--energy sector and between $\ket{\uparrow,\downarrow} \text{ and }\ket{\downarrow,\uparrow}$ in the low--energy sector with frequency $ 4J^2/U$. 
The tunnel couplings are chosen asymmetrically, $\Gamma_1=(1-x)\Gamma$ and $\Gamma_2=x \Gamma $, so that the total coupling is given by $\Gamma$ while $x\in [0,1]$ controls the asymmetry. In the present section, we explain how the asymmetry parameter $x$ influences the relaxation from the initial state $\ket{\uparrow,0}$ towards the limit cycle given in Eq. \eqref{rho(t)limtcycle} and the amplitude of the persistent spin oscillations.
The discussion for the initial states $\ket{0,\sigma}$, $\ket{\sigma,0}$, $\ket{\uparrow\downarrow,\sigma}$, or $\ket{\sigma,\uparrow\downarrow}$ with $\sigma= \uparrow$ or $\downarrow$ is similar.

%%%%%%%%%%%%%%%%%%%%%%%%%%%%%%%%%%%%%%%%%%%%%%%%%%%%%%%%%%%%%%%%%%%%%%%%%%%%%%%%%%%%%%%%%%%%%
\subsection{Strong Coulomb interaction}
For a strong Coulomb--interaction, i.e., $U\gg J$ and $\Gamma \gg 4\frac{J^2}{U}$, the high--energy and relaxation dynamics occur on much shorter time scales than the persistent oscillations in the low--energy sector ($\ket{\uparrow,\downarrow}\leftrightarrow \ket{\downarrow,\uparrow}$)
and hence can be considered separately.

For times longer than $1/\Gamma$ and $1/J$ but shorter than $\frac{U}{4 J^2}$, the reduced state of the dimer can consist only of the three diagonal states
$\ket{\uparrow, \uparrow}\bra{\uparrow, \uparrow}$, $\ket{\uparrow, \downarrow}\bra{\uparrow, \downarrow}$, and $\ket{\downarrow, \uparrow}\bra{\downarrow, \uparrow}$
since
the coherent oscillations $\ket{\uparrow,\downarrow} \leftrightarrow \ket{\downarrow,\uparrow}$ have not yet started. As a consequence, the amplitude of the triplet--singlet coherence, related to the persistent oscillations, is simply given by 
\begin{equation}\label{T0Spudmpdu}
\left|\left<T_0\left|\rho\left|S\right>\right|\right.\right.= \frac{|p_{\uparrow,\downarrow}-p_{\downarrow,\uparrow}|}{2}\,,
\end{equation}
i.e., the difference in occupations 
$p_{\psi} = \left<\psi\left|\rho\right|\psi\right>$.
For an infinitely large Coulomb interaction, $U\rightarrow \infty$, we find this difference analytically (cf. Appendix \ref{sec:appUinf}),
\begin{equation}\label{T0S_Uinf}
|\bra{T_0}\rho\ket{S}|=\frac{1}{4}\left|1-\frac{2(1-x)}{1+ (1-x) x \frac{\Gamma^2}{J^2}}\right|\,,
\end{equation}
and show it in Fig. \ref{fig:ST_0+occupations_tJggG} a) and \ref{fig:ST_0+occupations_tJllG} a) as a function of $x$ with black lines.
As above, the coupling strengths are given by $\Gamma_1= (1-x) \Gamma$ and $\Gamma_2= x\, \Gamma$ where $x \in [0,1] $ controls the coupling asymmetry. In the extreme cases where only one dot is directly coupled to the bath, i.e., $x=0 \text{ or }1$, only either
$\ket{\downarrow,\uparrow}$ or $\ket{\uparrow,\downarrow}$ can be occupied (in addition to $\ket{\uparrow,\uparrow}$), resulting in a maximal difference $|p_{\uparrow,\downarrow}-p_{\downarrow,\uparrow}|=\frac{1}{2}$ and, therefore, maximal amplitude $\frac{1}{4}$ of the persistent oscillations (cf. black lines in Fig. \ref{fig:ST_0+occupations_tJggG} a) and \ref{fig:ST_0+occupations_tJllG} a)). 

For $x= \frac{1}{2}+ \frac{J^2}{\Gamma^2}-\frac{1}{2}\sqrt{1+ 4 \frac{J^4}{\Gamma^4}}$, in contrast, the relaxation dynamics leads to equal occupations $p_{\uparrow,\downarrow}=p_{\downarrow,\uparrow}=\frac{1}{4}$ and, thus, to no persistent oscillations. 
For strong hopping, $J\gg \Gamma$, the equality $p_{\uparrow,\downarrow}=p_{\downarrow,\uparrow}$ is true for nearly symmetric coupling $\Gamma_1 \approx \Gamma_2$ ($x \approx \frac{1}{2}$) because the asymmetric states $\ket{\uparrow,0}$ and $\ket{0,\uparrow}$ become equally populated before the relaxation takes place
(cf. black line in  Fig. \ref{fig:ST_0+occupations_tJggG} a) ). 
Away from the strong--hopping regime,
the transitions from the high--energy to the low--energy sector occur on time scales smaller than $1/J$ and thus locally, essentially preserving the state asymmetry. 
The equality $p_{\uparrow,\downarrow}=p_{\downarrow,\uparrow}$ can be then only reached by compensation from the coupling asymmetry (related to the initial state), $\Gamma_1 > \Gamma_2$, i.e. when 
$x$ shifts towards lower values than $x=\frac{1}{2}$ for increasing $\Gamma$
(cf. the black line in Fig. \ref{fig:ST_0+occupations_tJllG} a)).

%%%%%%%%%%%%%%%%%%%%%%%%%%%%%%%%%%%%%%%%%%%%%%%%%%%%%%%%%%%%%%%%%%%%%%%%%%%%%%%%%%%%%%%%%%%%%
\subsection{Finite Coulomb interaction}

For a finite Coulomb interaction $U$, 
the interplay between the relaxation, the oscillations in the high-- and in the low--energy sector is more complex than in the ultra--strong Coulomb interaction case, as seen in  Fig. \ref{fig:ST_0+occupations_tJggG} a) and \ref{fig:ST_0+occupations_tJllG} a). In particular, when the populations $p_{\uparrow,\downarrow}$ and $p_{\downarrow,\uparrow}$ are equal for infinite Coulomb interaction, the presence of oscillations in the low--energy sector during the relaxation process generates a nonzero population difference for finite Coulomb interaction. This population difference (cf. Eq. \eqref{T0Spudmpdu}) leads to persistent oscillations even if there are no oscillations for infinite Coulomb interaction (cf. dashed lines in Fig. \ref{fig:ST_0+occupations_tJggG} a) and \ref{fig:ST_0+occupations_tJllG} a) and $\blacksquare$, $\square$, $\blacklozenge$ and $\lozenge$ of Fig. \ref{fig:ST_0+occupations_tJggG} b) and \ref{fig:ST_0+occupations_tJllG} b)).
In contrast, when the populations differ maximally ($x=0$ or $1$), the population difference and thus the oscillation amplitude will be decreased by the oscillations in the low--energy sector (cf. dashed lines in Fig. \ref{fig:ST_0+occupations_tJggG} a) and \ref{fig:ST_0+occupations_tJllG} a) and $\blacktriangle$, $\vartriangle$, $\CIRCLE $ and $\Circle$ of Fig. \ref{fig:ST_0+occupations_tJggG} b) and \ref{fig:ST_0+occupations_tJllG} b)).

The increase or decrease of the oscillation amplitude results from the interplay between the relaxation processes at the rate $\Gamma$ and the oscillations in the low--energy sector with frequency $\Delta E \approx 4\frac{J^2}{U}$.
In a large--hopping regime, i.e., $J\gg \Gamma$, 
and for $J$ and $U$ of the same order, 
the oscillations in the high-- and low--energy sector are present at the same time, leading to an interplay between these oscillations resulting in an $x$-axis shift in Fig. \ref{fig:ST_0+occupations_tJggG} a) towards higher values of $x$. 
This interplay can also be seen when looking at the populations as a function of time, shown in $\vartriangle$ and $\square$ of Fig. \ref{fig:ST_0+occupations_tJggG} b).

\subsection{Finite temperature}
The above discussion refers to zero temperature of the environment. For finite temperatures, the amplitude of the spin oscillations vanishes exponentially for late times with the rate $\sim \Gamma \exp(-\beta U/2)$ (cf. Ref.~\cite{kleinherbersRelaxationDynamicsHubbard2020}). 
Hence, observability of the spin oscillations requires the temperature to be small compared to the Coulomb interaction $U$. 
Also further experimental sources of decoherence, leading to the decay of the spin--oscillations, must correspond to decoherence times larger than the inverse frequency $U/(4 J^2)$ of the oscillations in the low--energy sector.

%%%%%%%%%%%%%%%%%%%%%%%%%%%%%%%%%%%%%%%%%%%%%%%%%%%%%%%%%%%%%%%%%%%%%%%%%%%%%%%%%%%%%%%%%%%%%
\section{Conclusions and Experiment requirements }\label{sec:Exp}

In this work, we studied the relaxation processes from the high-- to the low--energy sector for a Fermi--Hubbard dimer coupled to separate fermionic baths. 
During the relaxation, the dimer may get trapped away from its ground state in a limit cycle of persistent low--energy spin oscillations. 
We showed that 
the amplitude of these oscillations strongly depends on 
the asymmetry of the coupling of both sites
to their baths. 
The determining factors are
oscillations in the high--energy sector, $\ket{\uparrow,0}\leftrightarrow \ket{0,\uparrow}$, relaxation process, and oscillations in the low--energy sector, $\ket{\uparrow,\downarrow}\leftrightarrow \ket{\downarrow,\uparrow}$.
Understanding of these relations opens the opportunity for external control of the relaxation processes. 
For a strong onsite Coulomb interaction, we obtained an analytic connection between the oscillation amplitude and the asymmetry of the tunnel couplings. 
In that case, it is possible to modulate the amount of the persistent oscillations in the final state
by only changing the couplings to baths. 
In order to obtain the maximal persistent oscillations, the couplings to the baths must be maximally asymmetric, i.e., $x=0$ or $x=1$.

%%%%%%%%%%%%%%%%%%%%%%%%%%%%%%%%%%%%%%%%%%%%%%%%%%%%%%%%%%%%%%%%%%%%%%%%%%%%%%%%%%%%%%%%%%%%%
\section*{Acknowledgments}
The authors thank Gernot Schaller for fruitful discussions and
valuable feedback on the manuscript.
We gratefully acknowledge funding by the Deutsche Forschungs\-gemeinschaft (DFG, German Research Foundation) --- Project 278162697 --- SFB 1242.

%%%%%%%%%%%%%%%%%%%%%%%%%%%%%%%%%%%%%%%%%%%%%%%%%%%%%%%%%%%%%%%%%%%%%%%%%%%%%%%%%%%%%%%%%%%%%
\section*{Data Availability}
All code and data used and plotted are freely available in Ref. \cite{DUEDATA-2026-MRJ68LNT_2026} (\href{https://doi.org/10.71955/DUEDATA-2026-MRJ68LNT}{https://doi.org/10.71955/DUEDATA-2026-MRJ68LNT}).

%%%%%%%%%%%%%%%%%%%%%%%%%%%%%%%%%%%%%%%%%%%%%%%%%%%%%%%%%%%%%%%%%%%%%%%%%%%%%%%%%%%%%%%%%%%%%
\appendix

\section{Redfield equation for $U\rightarrow \infty$}\label{sec:appUinf}

For infinitely large Coulomb interaction, $U\rightarrow \infty$, the Redfield equation, Eq. \eqref{RedII}, becomes $\frac{\mathrm{d}}{\mathrm{d}t}\rho(t)=\mathcal{L}\rho(t)$ with the superoperator
\begin{equation}
  \mathcal{L}= \left(
\begin{array}{ccccccc}
 -2 \Gamma_2 & 0 & i J & -i J & 0 & 0 & 0 \\
 0 & -2 \Gamma_1 & -i J & i J & 0 & 0 & 0 \\
 i J & -i J & -\Gamma_2-\Gamma_1 & 0 & 0 & 0 & 0 \\
 -i J & i J & 0 & -\Gamma_2-\Gamma_1 & 0 & 0 & 0 \\
 \Gamma_2 & 0 & 0 & 0 & 0 & 0 & 0 \\
 0 & \Gamma_1 & 0 & 0 & 0 & 0 & 0 \\
 \Gamma_2 & \Gamma_1 & 0 & 0 & 0 & 0 & 0 \\
\end{array}
\right)
\end{equation}
for the subspace $\{$$\ket{\uparrow,0}\bra{\uparrow,0}, \ket{0,\uparrow}\bra{0,\uparrow},$ $\ket{0,\uparrow}\bra{\uparrow,0},$ $\ket{\uparrow,0}\bra{0,\uparrow},$ $ \ket{\uparrow,\downarrow}\bra{\uparrow,\downarrow},$ $\ket{\downarrow,\uparrow}\bra{\downarrow,\uparrow},$ $\ket{\uparrow,\uparrow}\bra{\uparrow,\uparrow}$$\}$. 
With this, we calculate the finial state
\begin{equation}
\begin{split}
     \rho_\infty&=\lim_{t\rightarrow \infty}e^{\mathcal{L}t}\rho_0\\
     &= \frac{1}{2}\ket{\uparrow,\uparrow}\bra{\uparrow,\uparrow}+ p_{\uparrow,\downarrow}\ket{\uparrow,\downarrow}\bra{\uparrow,\downarrow}+p_{\downarrow,\uparrow}\ket{\downarrow,\uparrow}\bra{\downarrow,\uparrow}
\end{split}
\end{equation}
that results from the relaxation when starting with the initial state $\rho_0= \ket{\uparrow,0}\bra{\uparrow,0}$. The populations are
\begin{equation}
    p_{\uparrow,\downarrow}=\frac{\Gamma_2 \left(J^2 + \Gamma_1 (\Gamma_1+\Gamma_2)\right)}{2 (\Gamma_1+\Gamma_2) \left(\Gamma_1 \Gamma_2+J^2\right)}
\end{equation}
and 
\begin{equation}
    p_{\downarrow,\uparrow}= \frac{\Gamma_1 J^2}{2 (\Gamma_1+\Gamma_2) \left(\Gamma_1 \Gamma_2+J^2\right)}\,
\end{equation}
and it follows Eq. \eqref{T0S_Uinf}.

%%%%%%%%%%%%%%%%%%%%%%%%%%%%%%%%%%%%%%%%%%%%%%%%%%%%%%%%%%%%%%%%%%%%%%%%%%%%%%
\bibliography{Literatur}

\end{document}